\documentclass[11pt]{article}

\usepackage[T1]{fontenc}
\usepackage[utf8]{inputenc}
\usepackage{lmodern}
\usepackage[margin=1in]{geometry}
\usepackage{setspace}
\usepackage{amsmath,amssymb}
\usepackage{graphicx}
\usepackage{booktabs}
\usepackage{caption}
\usepackage[authoryear,round]{natbib}
\usepackage{xcolor}
\usepackage[colorlinks=true,linkcolor=blue!60!black,citecolor=blue!60!black,urlcolor=blue!60!black]{hyperref}
\usepackage{enumitem}
\usepackage{microtype}
\usepackage{placeins}
\setlist{itemsep=2pt,topsep=4pt}
\title{Zero-Shot Large Language Models Cannot Effectively Impute Missing Network Nodes}
\author{Wenchang Wang\\
\small Department of Communication Studies, Northwestern University\\
\small \texttt{wenchangwang@u.northwestern.edu}}
\date{November 2026}

\begin{document}
\doublespacing
\maketitle

\begin{abstract}
\noindent Missing nodes have long been a central challenge in social network analysis, as unobserved actors and ties substantially affect estimates of network connectivity, social boundaries, and relational associations. The emergence of large language models (LLMs) offers an opportunity to address this problem by constructing social interactions from demographic attributes, historical text, and partial relational context. Yet whether such constructed interactions reproduce empirical network relationships---and whether networks reconstructed in this way distort downstream statistical estimates---remains unclear. To address this question, I conduct a systematic evaluation across eight empirical networks and seven node-missingness rates, comparing two zero-shot LLMs with logistic regression, gradient boosting, and a structural heuristic on tie recovery, downstream network estimates, and confidence-interval coverage. Supervised models provide the stronger overall baseline for tie recovery, and text-based prompts add little gain. Raw prediction scores also decouple ranking accuracy from connectivity: configurations with similar ranking accuracy produce sharply different estimates of mean degree. After probability calibration with full attributes and structure, supervised models closely recover group homophily, whereas LLM imputations strongly attenuate it. Node-level prediction-powered correction using verified ties restores confidence-interval coverage close to nominal levels, with interval widths close to or slightly wider than estimation from the verified sample alone. These findings indicate that simple zero-shot LLMs remain strongly limited for imputing missing network nodes.
\end{abstract}

\section{Introduction}

Social networks are built on nodes and ties, which provide key empirical evidence for understanding relationship formation \citep{granovetter1973weak}, the flow of social capital \citep{borgatti2009network}, and social boundaries \citep{mcpherson2001birds}. Unlike tabular survey data, where a non-respondent removes a single observation, a missing node removes all relationships incident to that actor simultaneously \citep{kossinets2006missing}, because each tie---observed or imputed---enters individual degree, community density, and cross-group mixing at the same time. Incomplete node coverage alters measured connectivity and group mixing \citep{smith2013coverage} and biases regression estimates of network formation \citep{huisman2009imputation,krause2020missing}. Reconstructing missing nodes has therefore remained a central problem in network science, directly shaping substantive conclusions about a community.

Traditional methods for network imputation face clear limitations when entire nodes are unobserved. Structural heuristics rely on observed local neighborhoods that degrade rapidly as node missingness increases \citep{adamic2003friends,libennowell2007link}. Exponential random graph models (ERGMs) formalize structural dependencies among non-respondents \citep{robins2004missing}, and Bayesian data augmentation propagates uncertainty over missing ties and actors \citep{koskinen2010augmentation,koskinen2013partially}, yet both scale poorly to large graphs and do not directly incorporate unstructured text. Supervised link-prediction models combine attributes, text features, and observed structure, but lose training examples as node missingness grows and suffer from probability miscalibration when trained on sampled ties and non-ties \citep{prentice1979casecontrol,krause2020missing}.

Large language models (LLMs) offer a distinct alternative. Generative AI has expanded the tools available for social research \citep{bail2024generative,grossmann2023transformation}, with LLMs widely used to simulate survey respondents and human-subject experiments \citep{argyle2023outofone,aher2023simulation}, power agent-based models as stand-ins for social actors \citep{kozlowski2025simulating}, and generate synthetic social networks \citep{chang2025networks,papachristou2025networks}. By encoding two actors' demographics, historical messages, and known relationships in natural language, an LLM produces zero-shot tie predictions without fitting a model on observed ties. Whether this behavioral-simulation capability effectively imputes missing nodes in empirical networks---and whether the resulting completed networks preserve or distort downstream statistical inference---remains unexamined.

In this study, I evaluate LLM-based missing-node imputation across eight real-world datasets covering online discussions (Wikipedia, Reddit's r/ChangeMyView, Cross Validated), rural Indian villages (Karnataka Wave 1, Karnataka Wave 2, and experimental RCT villages), school friendships (Glasgow), and university Facebook networks (Facebook100). I randomly mask 10\% to 95\% of nodes, hiding all target-network ties incident to them while retaining their attributes, historical text, and known side relations. Across identical candidate pools, I compare two zero-shot LLMs---the open-weights Qwen3-8B across all seven masking rates and the commercial gpt-6-luna at 20\% masking---with logistic regression, gradient boosting, and Adamic--Adar under combinations of attributes, text, and structure. I trace predicted ties into downstream estimates of mean degree, within-group tie share, and dyadic homophily regression, and evaluate probability calibration alongside node-level prediction-powered inference (PPI) \citep{wang2020postprediction,angelopoulos2023ppi,egami2023dsl} using a 10\% verified-node sample.

Four empirical findings emerge. First, supervised learning provides the stronger overall baseline for tie recovery across datasets and missingness rates, and text-based LLM prompts add little accuracy. Second, raw prediction scores decouple ranking accuracy from connectivity: configurations with a pool AUC of 0.705 yield mean-degree biases of $+4\%$ and $+222\%$, with raw supervised scores overpredicting degree and raw LLM scores underpredicting it. Third, after probability calibration with both attributes and structure---where supervised models recover homophily with a median relative bias of $+0.8\%$---LLM imputations strongly attenuate group homophily (median $-29.6\%$, reaching $-85\%$ in village networks). Fourth, node-level PPI restores nominal 95\% confidence-interval coverage from 15--38\% to 91--95\%, with interval widths close to or slightly wider than estimation from verified nodes alone (median width ratio 1.04 for Qwen3-8B across rates, 1.04 for gpt-6-luna at 20\% masking, and 1.00 for conventional methods).

This study therefore demonstrates that zero-shot LLM imputation of missing network nodes is unreliable: not only does it fail to outperform conventional statistical methods, but the inherent biases of language models also introduce more severe distortions into downstream statistical estimates.

\section{Related work}

\paragraph{The importance of network completeness.}
Missing-data theory links the observation process directly to the validity of statistical estimates \citep{rubin1976missing}. In social networks, relational dependence amplifies missingness because omitting one actor removes every tie incident to it. Empirical and simulation studies of random node loss and survey non-response document substantial distortions in degree distributions, centrality, and community structure \citep{kossinets2006missing,smith2013coverage}. Because homophily and mixing patterns measure how social categories organize interaction \citep{mcpherson2001birds,newman2003mixing}, incomplete node coverage affects both descriptive summaries of connectivity and explanatory models of social boundaries. Evaluations of network missing-data treatments therefore judge imputation procedures by their preservation of downstream network statistics and model parameters \citep{huisman2009imputation,krause2020missing}.

\paragraph{Traditional methods for network imputation.}
Existing approaches to reconstructing incomplete networks span statistical network models and link-prediction algorithms. Exponential random graph models represent non-respondents through structural dependencies among observed ties and actor attributes \citep{robins2004missing}. Bayesian data augmentation incorporates uncertainty about missing ties, attributes, and actors \citep{koskinen2010augmentation,koskinen2013partially}, while likelihood-based methods account for network sampling \citep{handcock2010sampled} and stochastic block reconstructions infer missing and spurious interactions from global regularities \citep{guimera2009missing}. Link-prediction methods rank candidate pairs using shared neighbors \citep{adamic2003friends} and broader topological or dyadic similarity features \citep{libennowell2007link,lu2011link}. When text is available, language-style similarity \citep{kovacs2020language} and semantic or content-based textual representations \citep{liu2026similarity} supply additional dyadic predictors. Under heavy node missingness, however, topological features vanish around unobserved actors, and supervised classifiers lose training nodes while remaining sensitive to case-control base-rate shifts \citep{prentice1979casecontrol}.

\paragraph{LLMs for simulating human behavior and their potential for network imputation.}
Computational social science and communication research use language models both as measurement instruments and as behavioral simulators \citep{ziems2024css,zhou2026prompt}. In measurement tasks, LLMs perform text annotation \citep{gilardi2023annotation}, qualitative coding \citep{than2025coding}, and numerical scoring of unstructured records \citep{asirvatham2026measurement}. In behavioral simulation, LLMs replicate survey responses and human-subject experiments \citep{argyle2023outofone,aher2023simulation}, support automated survey and experimental designs \citep{valenzuela2025survey,manning2024automated}, and serve as stand-ins for social agents in agent-based models \citep{kozlowski2025simulating}. Grounding prompts in detailed individual self-reports further improves behavioral alignment \citep{park2026selfreports}. Extending these simulations to relational settings, recent studies examine how LLM agents form and evolve social networks \citep{chang2025networks,papachristou2025networks}. These capabilities make zero-shot LLMs a direct candidate for missing-node imputation, allowing a single language interface to integrate actor attributes, messages, and known context without training on observed ties.

Evaluations of synthetic social data also document gaps between surface realism and statistical fidelity. Synthetic survey samples match marginal averages while distorting response variance and regression relationships \citep{bisbee2024synthetic}. Model-generated opinions misalign with demographic groups \citep{santurkar2023opinions}, and LLM predictions of experimental outcomes track directional effects while overstating magnitudes \citep{ashokkumar2026experiments}. In generated networks, \citet{chang2025networks} observe realistic structural metrics alongside excess political homophily. Evaluating whether LLM-imputed nodes support valid downstream inference connects directly to post-prediction inference, which shows how prediction errors bias regression estimates and invalidate confidence intervals \citep{wang2020postprediction,motwani2023revisiting}. Prediction-powered inference (PPI) \citep{angelopoulos2023ppi} and design-based supervised learning (DSL) \citep{egami2023dsl} address this problem by pairing predictions with an error correction estimated from verified labels, as demonstrated in AI-assisted image coding \citep{maranca2025dslimage}. Efficiency-focused extensions \citep{angelopoulos2023ppiplus} and mixed-subjects designs \citep{broska2025mixed} further link the precision gain of predictions to their accuracy. I apply this framework at the node level, evaluating both the reconstruction accuracy of LLM-imputed nodes and the inferential value of their predictions relative to verified ties.

\FloatBarrier
\section{Data and research design}

\subsection{Networks and information available for imputation}

Table~\ref{tab:data} summarizes the eight datasets. The three online datasets contain replies among Wikipedia editors, participants in Reddit's r/ChangeMyView, and users of Cross Validated. Historical messages and interactions supply predictors for relationships in a subsequent observation window. The remaining datasets cover village social and economic relationships, school friendships, and Facebook friendships. They provide node attributes and, where available, additional relationships such as kinship or previous-wave friendships. The datasets contain one or more component networks; all target relationships are represented as undirected ties.

\begin{table}[htbp]
\centering\small
\caption{Network datasets. Node and tie counts are totals across component networks. Available information comprises attributes (D), historical text (T), and observed structure or known relationships (S).}
\label{tab:data}
\begin{tabular}{lrrrll}
\toprule
Dataset & Networks & Nodes & Ties & Group & Information \\
\midrule
Wikipedia & 1 & 1,090 & 4,191 & Admin status & D, T, S \\
ChangeMyView & 1 & 1,339 & 3,969 & --- & D, T, S \\
Cross Validated & 1 & 1,110 & 4,662 & --- & D, T, S \\
Karnataka W1 & 75 & 16,995 & 62,460 & Caste & D, S \\
Karnataka W2 & 75 & 16,228 & 131,589 & Caste & D, S \\
RCT villages & 70 & 13,756 & 50,851 & Caste & D, S \\
Glasgow & 1 & 50 & 81 & Smoking & D, S \\
Facebook100 & 10 & 18,865 & 663,728 & Dorm & D, S \\
\bottomrule
\end{tabular}
\end{table}

The online data are organized through ConvoKit \citep{chang2020convokit}. The Wikipedia corpus originates in research on language and power \citep{danescu2012echoes}, and the ChangeMyView corpus originates in research on persuasion in online discussions \citep{tan2016winning}. The village data draw on the Karnataka microfinance and favor-exchange studies \citep{banerjee2013diffusion,jackson2012quilts}, together with later experimental village and multiplexing waves \citep{banerjee2019gossips,chandrasekhar2026multiplexing}. Facebook100 supplies university friendship networks with demographic attributes \citep{traud2012facebook}. Glasgow is the 50-pupil extract of the Teenage Friends and Lifestyle Study distributed with RSiena.

I organize predictors into three information groups. \textbf{Attributes (D)} describe the individuals or households, including activity profiles, demographics, and available dyadic attributes. \textbf{Text (T)} captures users' historical messages through sentence embeddings \citep{reimers2019sentence} for supervised models and message excerpts for the LLMs. \textbf{Structure (S)} includes relationships visible after masking and known side relations. Online datasets support seven combinations: D, T, S, D+T, D+S, T+S, and D+T+S. The other datasets support D, S, and D+S. I compare these information combinations through tie recovery and downstream statistical estimates.

\subsection{Masking and imputation}

I randomly mask 10\%, 20\%, 35\%, 50\%, 65\%, 80\%, or 95\% of nodes and hide all target-network ties incident to them. Attributes, historical text, and known side relations remain available. Each masked ego receives a common candidate pool of up to 50 nodes, containing up to 10 true partners and sampled non-partners. Every imputer evaluates the same candidate pairs. Prediction accuracy is measured by the mean within-ego area under the receiver operating characteristic curve (pool AUC) \citep{fawcett2006roc}.

I compare two LLMs with three conventional imputers. Adamic--Adar scores candidates through shared neighbors \citep{adamic2003friends}. Logistic regression and gradient boosting learn from visible nodes that are temporarily masked during training, aligning the prediction task with the missing-node setting. Both LLMs, the open-weights Qwen3-8B \citep{yang2025qwen3} and the commercial gpt-6-luna, receive the same natural-language description of the two nodes and their available information and answer a pairwise Yes/No question. The score is the normalized probability of the two answers. The LLMs operate zero-shot, whereas logistic regression and gradient boosting learn from the observed portion of the network. Qwen3-8B is evaluated at all seven masking rates; gpt-6-luna is evaluated at 20\% masking, on prompts identical to those given to Qwen3-8B. Two-model comparisons therefore use the 20\% rate, and results across rates refer to Qwen3-8B.

\subsection{Downstream estimates and correction}

I retain observed ties and use predicted probabilities for the missing portion of the network. Candidate-pool contributions receive inverse sampling weights so that the resulting estimates represent the full set of potential relationships \citep{horvitz1952sampling}. The evaluation tracks mean degree, the share of ties within the same group, the same-group coefficient in a dyadic logistic regression, and a regression of node degree on attributes. Mean degree measures connectivity; the within-group share measures the allocation of relationships across group boundaries; the dyadic coefficient measures the association between group similarity and ties conditional on other attributes and known relationships. In ChangeMyView and Cross Validated, the focal dyadic coefficient measures the association between differences in historical activity and ties.

Each estimate is compared with its complete-network benchmark. I report relative bias for mean degree and focal coefficients, and percentage-point differences for the within-group share. The dyadic regression benchmark is fitted with weighted sampling of node pairs. An oracle imputer supplies the observed labels to the same candidate-pool evaluation, providing a reference for the approximation introduced by pooling.

Calibration aligns prediction scores with event probabilities \citep{guo2017calibration}, addressing base-rate shifts when classifiers learn from sampled cases and controls \citep{prentice1979casecontrol}. I compare three ways of using the predictions. \textit{Raw imputation} uses the predicted tie probabilities directly. \textit{Calibration} fits a weighted logistic calibration model \citep{platt2000probabilities} using verified relationships from approximately 10\% of masked egos, with scores floored before the logit transformation at $10^{-30}$ for Qwen3-8B and at $4.8\times10^{-7}$ for gpt-6-luna, whose API returns quantized probabilities. A floor of $10^{-6}$ would collapse most Qwen3-8B scores to one value; Appendix~\ref{sec:clip} reports this alternative. \textit{Prediction-powered inference (PPI)} adds an estimated prediction-error correction to the calibrated total. For an ego-level contribution $t_i$, the correction takes the form
\begin{equation}
\widehat T_{\mathrm{PPI}}
= T_{\mathrm{obs}} + \sum_{i\in M} t_i(\widehat p)
+ \frac{|M|}{|L|}\sum_{i\in L}\left[t_i(y)-t_i(\widetilde p)\right],
\label{eq:ppi}
\end{equation}
where $M$ contains the masked egos, $L$ contains the verified egos, and $\widetilde p$ uses cross-fitted calibration for the correction term. The same verified sets are shared across methods. Complete-case analysis and estimation from verified nodes alone provide two additional comparisons.

For each dataset and masking rate, the evaluation uses ten draws of verified egos and 200 ego-bootstrap replicates for nominal 95\% confidence intervals. Empirical coverage is the proportion of draws whose intervals contain the complete-network benchmark. I compare bias, interval coverage, and interval width across raw imputation, calibrated imputation, PPI correction, and estimation from the verified sample alone.

\section{Results}

\subsection{Supervised models recover missing nodes' ties more accurately than either LLM}

\begin{figure}[t]
\centering
\includegraphics[width=\textwidth]{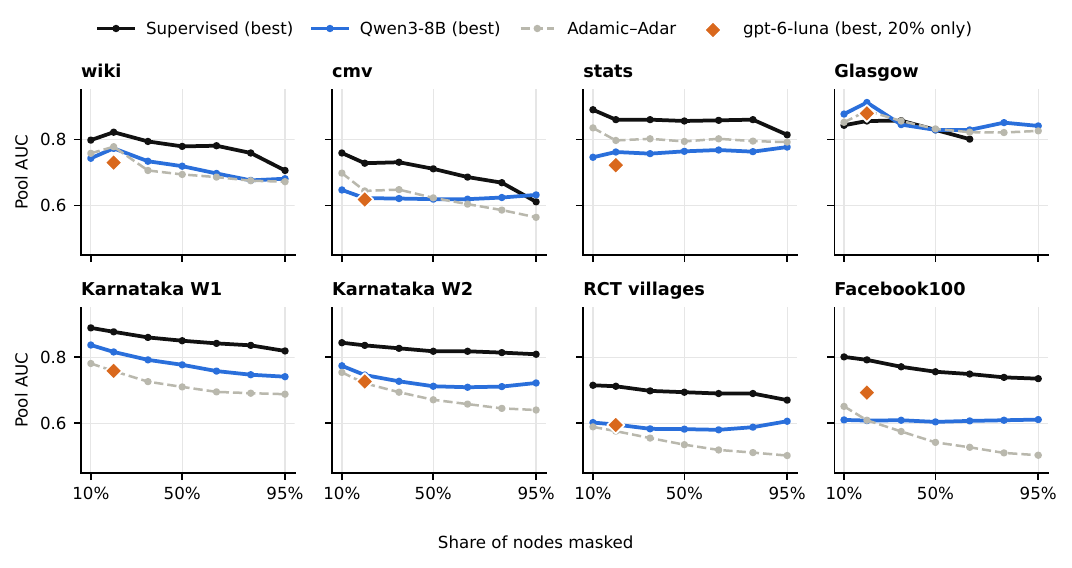}
\caption{Prediction accuracy across seven node-missingness rates. Each series reports the best available feature configuration within its model family; Adamic--Adar provides a structural reference. Diamonds show gpt-6-luna, evaluated at 20\% masking only. Supervised learning provides the stronger overall baseline. Fitted supervised results are unavailable for Glasgow at 80\% and 95\% masking.}
\label{fig:acc}
\end{figure}

Across datasets and node-missingness rates, supervised learning provides the stronger overall ranking of missing ties (Figure~\ref{fig:acc}). At 20\% masking, the best supervised configuration reaches a pool AUC of 0.822 on Wikipedia and 0.877 on Karnataka W1, compared with 0.773 and 0.816 for the best Qwen3-8B configurations and 0.730 and 0.759 for the best gpt-6-luna configurations. Each series tracks the highest-performing feature configuration within its model family across masking rates, with Adamic--Adar as a structural reference.

As missingness rises, supervised models lose both training nodes and observed structure, narrowing their advantage on the online datasets. In extreme low-data regimes, Qwen3-8B exceeds supervised models: at 95\% masking on ChangeMyView, its best configuration reaches 0.632 versus 0.611 for supervised models, and on the 50-node Glasgow network at 20\% masking Qwen3-8B reaches 0.912 and gpt-6-luna 0.879, versus 0.856. On Wikipedia, supervised models retain a lead at 95\% masking (0.706 versus 0.681), and on the village and Facebook networks supervised baselines maintain a consistent lead across all missingness rates.

\begin{figure}[t]
\centering
\includegraphics[width=\textwidth]{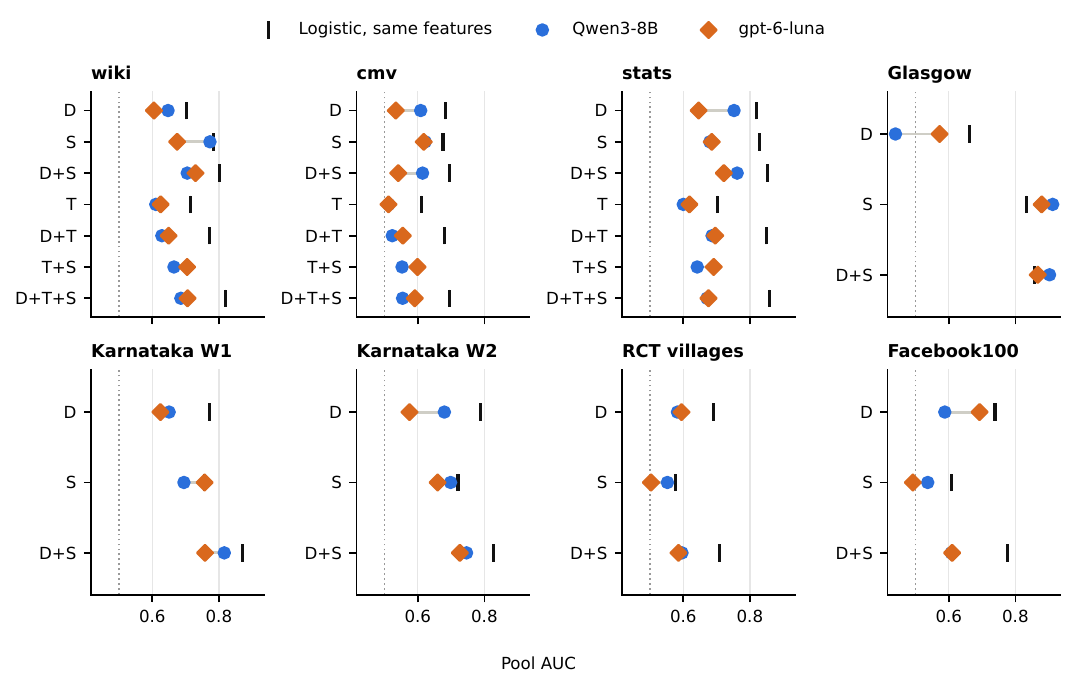}
\caption{Prediction accuracy of the two LLMs at 20\% masking, by feature set. Logistic regression with the same features is shown where available; the T+S combination was not fitted. The dotted line marks chance.}
\label{fig:twoacc}
\end{figure}

The two LLMs rank ties about equally well at 20\% masking (Figure~\ref{fig:twoacc}). gpt-6-luna exceeds Qwen3-8B in 18 of 36 dataset--feature configurations, with a median AUC difference of 0.001. Comparing each model's best configuration, Qwen3-8B is ahead on seven of the eight datasets (by only 0.001 on the RCT villages), and gpt-6-luna is ahead on Facebook100 (0.693 versus 0.608).

Text-based prompts provide little improvement in tie recovery for either model. The text-only prompt on ChangeMyView performs near chance at approximately 0.51 AUC for both. On Wikipedia, adding attributes and text to the structure-only prompt lowers the AUC of Qwen3-8B from 0.77 to 0.69, while gpt-6-luna rises from 0.68 to 0.71.

\subsection{Raw tie scores distort network connectivity at similar AUC}

\begin{figure}[t]
\centering
\includegraphics[width=0.75\textwidth]{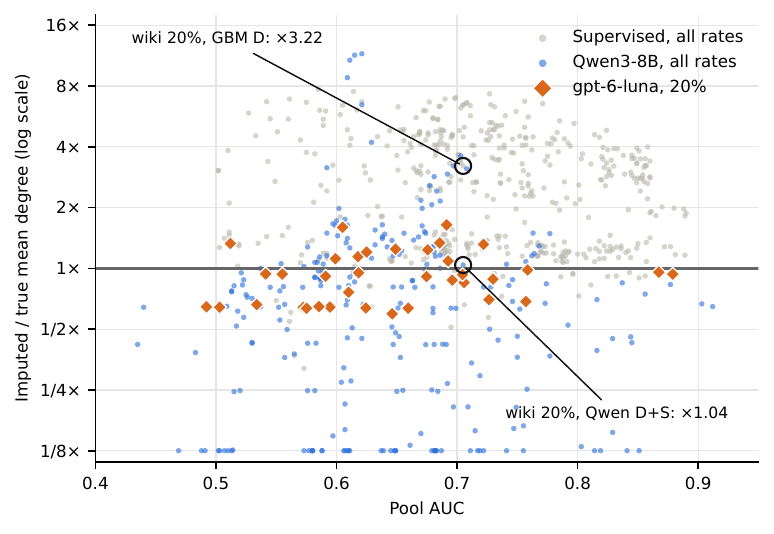}
\caption{Ranking accuracy and mean-degree bias using raw scores. Each point is an imputer configuration at a dataset--masking-rate combination. The vertical axis is the ratio of estimated to true mean degree (log scale); points below $1/8$ are plotted at the lower boundary. gpt-6-luna is shown at 20\% masking only. Raw supervised scores overpredict connectivity, whereas raw LLM scores more often underpredict it.}
\label{fig:aucbias}
\end{figure}

Configurations with similar ranking accuracy produce sharply different estimates of network connectivity (Figure~\ref{fig:aucbias}). On Wikipedia at 20\% masking, Qwen3-8B using attributes and structure and gradient boosting using attributes both achieve a pool AUC of 0.705. Their raw completed networks yield mean-degree biases of approximately $+4\%$ for Qwen3-8B and $+222\%$ for gradient boosting.

Across dataset--masking-rate combinations, raw predictions from the two model families distort connectivity in opposite directions. Raw supervised predictions lie predominantly above the unbiased line (often 2$\times$ to 8$\times$ true mean degree), reflecting the base-rate shift from training on sampled ties and non-ties. Raw Qwen3-8B predictions lie predominantly below the unbiased line (often $1/2\times$ to $1/8\times$), reflecting very small predicted tie probabilities across most candidate pairs. At 20\% masking, excluding Glasgow, each LLM underestimates mean degree in 22 of 33 configurations; the median relative bias is $-23\%$ for Qwen3-8B and $-9\%$ for gpt-6-luna. AUC measures within-ego ordering of partners above non-partners, whereas mean degree sums predicted probabilities across all candidate pairs. Evaluating downstream network structure therefore depends on probability calibration as well as ranking accuracy.

\subsection{Input features govern homophily in a supervised baseline}

\begin{figure}[t]
\centering
\includegraphics[width=0.85\textwidth]{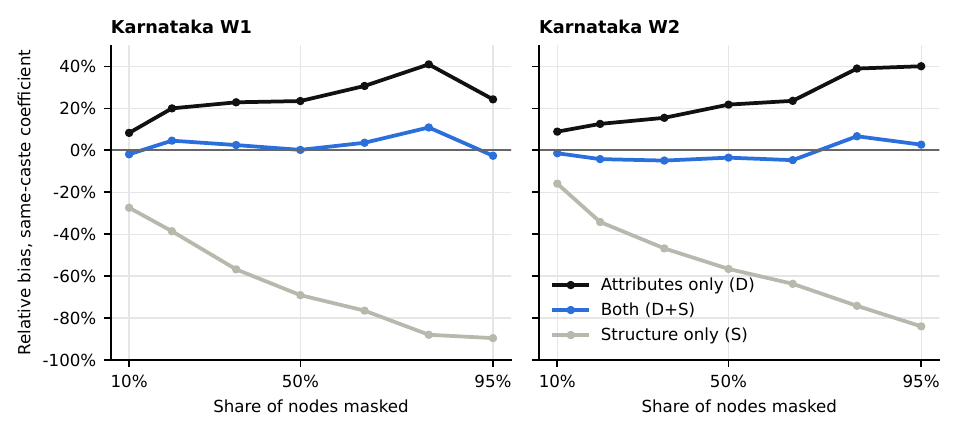}
\caption{Feature choices and caste homophily in a supervised baseline. Relative bias of the same-caste coefficient after raw logistic-regression imputation in the two Karnataka datasets. Attribute-only and structure-only imputers produce biases in opposite directions; combining both recovers estimates close to the complete-network benchmark.}
\label{fig:fs}
\end{figure}

Feature selection directly determines how an imputer reconstructs social boundaries. Figure~\ref{fig:fs} compares logistic-regression imputers supplied with attributes only (D), structure only (S), or both (D+S) in the two Karnataka village datasets. Attribute-only imputation overestimates the same-caste coefficient, structure-only imputation attenuates it, and combining attributes with structure yields estimates close to the complete-network benchmark.

At 20\% masking in Karnataka W1, the relative biases are $+20.0\%$ for attributes only, $-38.6\%$ for structure only, and $+4.6\%$ for their combination; at 80\% masking, they widen to $+41.0\%$, $-88.0\%$, and $+10.9\%$. Karnataka W2 exhibits the same ordering, with 80\%-masking biases of $+39.0\%$, $-74.2\%$, and $+6.7\%$. An attribute-only model allocates ties directly from group labels, amplifying measured homophily, whereas a structure-only model omits group membership and dilutes it. Combining attributes and structure preserves caste homophily in the supervised baseline.

\subsection{Calibrated LLM imputations attenuate group homophily}

\begin{figure}[t]
\centering
\includegraphics[width=\textwidth]{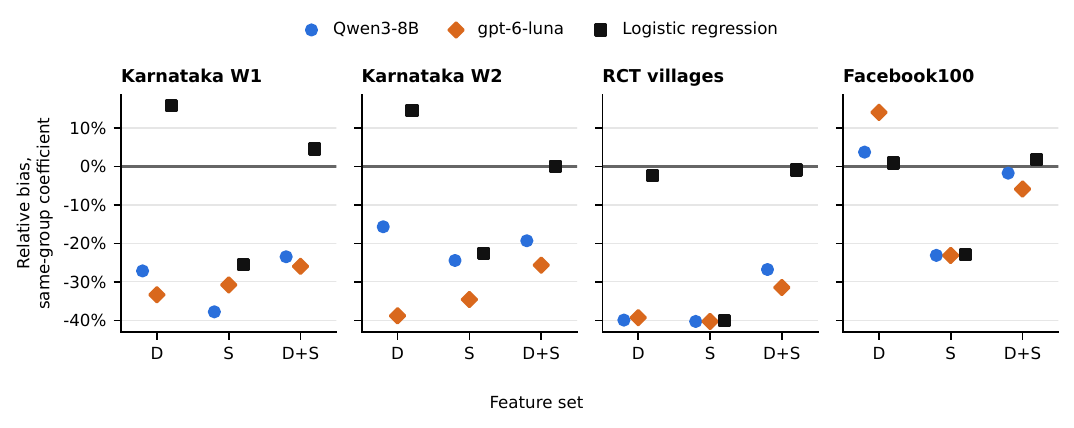}
\caption{Calibrated same-group coefficients for the two LLMs at 20\% masking, with logistic regression. Means over ten verified-set draws.}
\label{fig:twohom}
\end{figure}

Applying probability calibration on the 10\% verified-node sample with full attributes and structure (D+S) separates supervised models from both LLMs. At 20\% masking (Figure~\ref{fig:twohom}), the median relative bias of the same-group coefficient across Karnataka W1, Karnataka W2, the RCT villages, and Facebook100 is $-26\%$ for gpt-6-luna and $-21\%$ for Qwen3-8B, compared with $+1\%$ for logistic regression. Both LLMs attenuate the coefficient in all four networks under D+S, by 6--31\% for gpt-6-luna and 2--27\% for Qwen3-8B. Under attributes alone, gpt-6-luna overestimates the Facebook100 dorm coefficient ($+14\%$) and attenuates caste homophily in the villages ($-33\%$ to $-39\%$).

\begin{figure}[t]
\centering
\includegraphics[width=\textwidth]{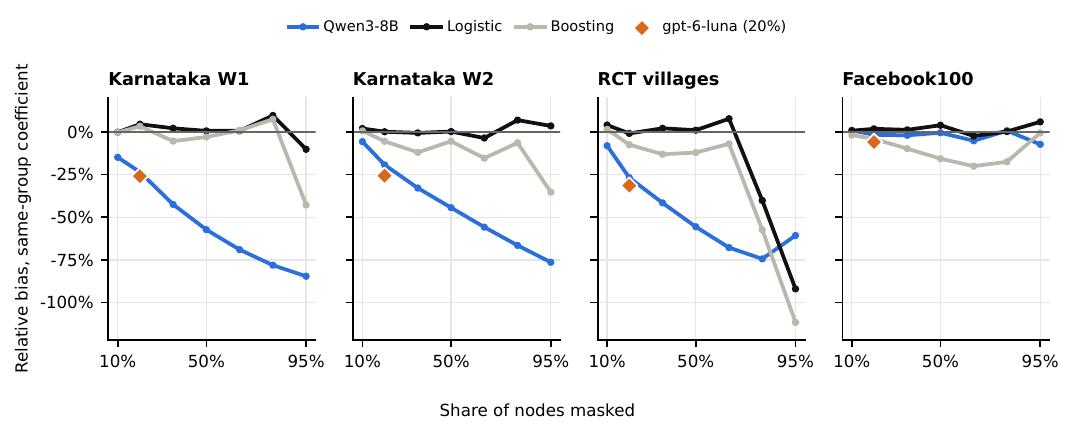}
\caption{Homophily after probability calibration. Relative bias of the same-group coefficient using attributes and structure (D+S), averaged across ten verified-set draws. Diamonds show gpt-6-luna, available at 20\% masking only. The group attribute is caste in the village datasets and dorm membership in Facebook100. Values below $-120\%$ are plotted at the lower boundary.}
\label{fig:llm}
\end{figure}

Across all seven masking rates, attribute-informed Qwen3-8B configurations have a median relative bias of $-29.6\%$ in the same-group coefficient, compared with $+0.8\%$ for supervised configurations (Figure~\ref{fig:llm}). The attenuation is concentrated in the villages, where the median is $-43.7\%$, and grows with missingness; on Facebook100 the D+S configuration stays within 7\% of the benchmark. For the within-group tie share, the median bias is $-7.6$ percentage points for Qwen3-8B versus $-0.4$ points for supervised models. At 20\% masking, the share bias is $-4.5$ points for Qwen3-8B and $-5.9$ points for gpt-6-luna.

At 80\% masking with D+S inputs, calibrated Qwen3-8B shifts the same-caste coefficient by $-78.1\%$ in Karnataka W1 and $-66.5\%$ in Karnataka W2, compared with $+9.6\%$ and $+6.9\%$ for calibrated logistic regression. In the RCT villages at 80\% masking, Qwen3-8B reaches $-74.4\%$ alongside a decline of $-40.2\%$ for logistic regression. Comparing feature conditions reveals a domain contrast (Appendix Table~\ref{tab:a1}). In the Karnataka villages at 80\% masking, supplying caste attributes reduces but does not remove the attenuation (from $-92\%$ under S alone to $-64\%$ under D alone and $-78\%$ under D+S in Karnataka W1), whereas logistic regression shifts from $-87\%$ to $+10\%$. On Facebook100 at 80\% masking, attribute-only Qwen3-8B overestimates the dorm coefficient by $+21.6\%$, and D+S is close to the benchmark ($+0.7\%$). The distortion of social boundaries thus varies in both magnitude and sign across social contexts and input features.

A regression across 252 calibrated Qwen3-8B and conventional imputer configurations in 28 dataset--masking-rate cells summarizes this gap (Table~\ref{tab:reg}). Adjusting for pool AUC, whether attributes are included, and dataset--rate fixed effects, the LLM indicator is associated with a 14.4-percentage-point more negative relative bias in the same-group coefficient and a 2.1-percentage-point lower within-group tie share. Probability calibration aligns aggregate tie rates while leaving group-level allocation bias in LLM-completed networks. gpt-6-luna is not included, because it is available at one rate.

\begin{table}[t]
\centering\small
\caption{Associations between imputer characteristics and calibrated bias. Coefficients and 95\% cluster-bootstrap intervals use 1,000 resamples of dataset--masking-rate cells. The sample contains Karnataka W1, Karnataka W2, RCT villages, and Facebook100. The LLM is Qwen3-8B. Dataset--rate fixed effects are included.}
\label{tab:reg}
\begin{tabular}{lccc}
\toprule
Outcome & Pool AUC & LLM indicator & Attributes included \\
\midrule
Relative bias, focal coefficient & 0.950 & $-0.144$ & 0.355 \\
 & [0.150, 1.689] & [$-0.248$, $-0.037$] & [0.257, 0.454] \\
Bias, within-group share & 0.305 & $-0.021$ & 0.039 \\
 & [0.176, 0.464] & [$-0.035$, $-0.008$] & [0.025, 0.054] \\
\bottomrule
\end{tabular}
\end{table}

\subsection{Prediction-powered correction restores coverage without narrowing intervals}

\begin{figure}[t]
\centering
\includegraphics[width=0.78\textwidth]{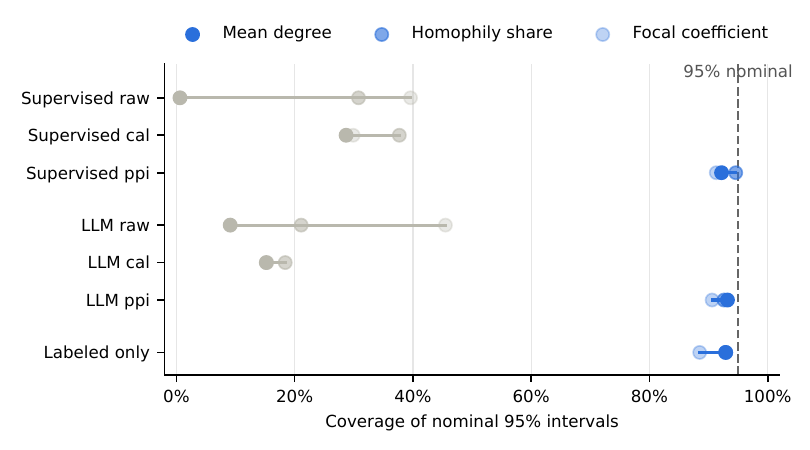}
\caption{Empirical coverage of nominal 95\% confidence intervals across masking rates; the LLM is Qwen3-8B. Prediction-powered correction restores coverage to 90.6--94.6\% across the displayed estimands and imputer families. Coverage averages combine the online, village, and Facebook datasets across available methods, masking rates, and verified-set draws. The conventional family labeled ``Supervised'' includes Adamic--Adar when calibration is available. Homophily summaries use datasets with a recorded group attribute.}
\label{fig:cov}
\end{figure}

Calibrated plug-in confidence intervals exhibit severe undercoverage across all three focal estimands (Figure~\ref{fig:cov}). For nominal 95\% intervals, empirical coverage ranges from 15.2\% to 37.7\%. For Qwen3-8B across rates, calibrated coverage is 15.2\% for mean degree and 18.4\% for the within-group share; for conventional methods, the corresponding figures are 28.7\% and 37.7\%. Calibration adjusts aggregate tie probabilities while leaving residual prediction errors in downstream inference.

Adding node-level prediction-powered correction (Equation~\ref{eq:ppi}) using the 10\% verified-node sample raises empirical coverage close to nominal levels. For Qwen3-8B, PPI yields 93.2\% coverage for mean degree, 92.6\% for the within-group share, and 90.6\% for the focal coefficient; for conventional methods, coverage reaches 92.2\%, 94.6\%, and 91.3\%.

\begin{figure}[t]
\centering
\includegraphics[width=0.72\textwidth]{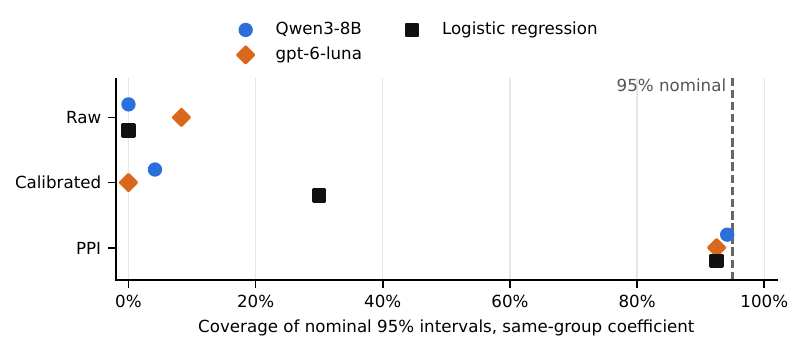}
\caption{Coverage of nominal 95\% intervals for the same-group coefficient at 20\% masking, averaged over the four village and Facebook datasets and the D, S, and D+S feature sets.}
\label{fig:twocov}
\end{figure}

The two-model comparison at 20\% masking gives the same ordering (Figure~\ref{fig:twocov}). For the village and Facebook same-group coefficients, calibrated coverage is 0--4\% for the LLMs and PPI coverage is 92--94\%. Over all datasets with estimates except Glasgow, gpt-6-luna PPI coverage is 80.9\% for mean degree, 90.5\% for the within-group share, and 92.1\% for the focal coefficient; the Qwen3-8B values are 82.4\%, 93.2\%, and 92.4\%. Labeled-only estimation at this rate covers 87.1\%, 90.0\%, and 85.7\%. Mean-degree coverage at 20\% masking is thus below nominal for both LLMs and for verified nodes alone.

Comparing PPI against estimation from the 10\% verified nodes alone isolates the precision contributed by imputed ties. Labeled-only estimation achieves 92.9\% coverage for mean degree, 92.9\% for the within-group share, and 88.5\% for the focal coefficient. The median ratio of PPI interval width to labeled-only interval width is 1.00 for conventional methods and 1.04 for Qwen3-8B, with the best individual imputer reaching 0.97. Once verified nodes are used to secure valid coverage, zero-shot LLM imputation provides no net precision gain over analyzing the verified sample alone. At 20\% masking the median ratio is 1.07 for Qwen3-8B and 1.04 for gpt-6-luna.

\FloatBarrier
\section{Discussion}
\label{sec:discussion}

\subsection{LLM agents as stand-ins for missing nodes}

Research on LLM-driven agent-based models and synthetic respondents treats language models as carriers of social knowledge about human behavior and interaction \citep{argyle2023outofone,kozlowski2025simulating,park2026selfreports}. Missing-node imputation tests that capability directly against observed social networks: the model must infer real actors' ties from their attributes, messages, and partial context so that the completed network recovers the community's statistical properties.

My evaluation shows that zero-shot LLM imputation, by two LLMs, lags supervised baselines on tie recovery across nearly all datasets, and derives little benefit from unstructured historical text. More broadly, the results separate three distinct properties of a completed network: pairwise ranking accuracy (AUC), aggregate connectivity scale (mean degree), and group-level tie allocation (homophily). Because each predicted tie simultaneously enters individual degree and cross-group mixing, evaluating missing-node imputation solely through link-prediction metrics misses major distortions in downstream social measurement \citep{ziems2024css,asirvatham2026measurement}.

\subsection{Why calibration fails to protect social boundaries}

Global probability calibration aligns predicted tie rates with observed density, yet it leaves large distortions in relational structure. In the Karnataka village networks, supervised logistic regression combining attributes and structure recovers caste homophily closely. Supplied with the same attributes, structural context, and calibration step, both LLMs still attenuate caste homophily: at 20\% masking under D+S, by 26--31\% for gpt-6-luna and 19--27\% for Qwen3-8B. For Qwen3-8B the attenuation grows with missingness, reaching 67--78\% at 80\% masking in the villages.

This divergence parallels documented gaps between aggregate plausibility and statistical association in synthetic social data. \citet{bisbee2024synthetic} show that LLM-generated survey samples match marginal averages while distorting regression relationships, and \citet{chang2025networks} show that LLM-generated networks reproduce aggregate topology while overstating political homophily. Comparing rural Indian villages with U.S.\ university dorms (Appendix Table~\ref{tab:a1}) highlights how model priors interact with specific social categories: on Facebook100, supplying dorm attributes alone leads Qwen3-8B to overestimate dorm homophily (+21.6\% at 80\% masking) and gpt-6-luna to do so at 20\% (+14\%), whereas in Indian villages supplying caste attributes only partly recovers caste homophily ($-30\%$ to $-96\%$ for attribute-only Qwen3-8B at 80\%; $-33\%$ to $-39\%$ for gpt-6-luna at 20\%). The LLMs therefore alter the measured strength of social boundaries in domain-dependent ways rather than introducing uniform random noise \citep{mcpherson2001birds,newman2003mixing}.

\subsection{Verification, correction, and the statistical value of imputed ties}

Because calibrated imputations retain structured prediction errors, plug-in confidence intervals fail severely (15--38\% coverage). Node-level prediction-powered inference corrects these errors using verified egos and restores coverage to 91--95\% \citep{angelopoulos2023ppi,egami2023dsl}.

Comparing PPI with labeled-only estimation separates statistical validity from statistical efficiency \citep{angelopoulos2023ppiplus,broska2025mixed}. Both estimators rely on the exact same 10\% verified-node sample, so their interval-width ratio directly measures the information added by the imputed 90\% of missing nodes. Median width ratios of 1.04 for Qwen3-8B and 1.00 for conventional methods show that, after correction, imputed ties contribute little or no net precision beyond the verified sample itself. Verified ties drive the inferential reliability of the completed network.

\subsection{Implications for network research}

These results point to three concrete practices for empirical network research with missing nodes. First, when observed ties are available for training, supervised models integrating attributes and structural context provide a stronger and more structurally faithful baseline than zero-shot LLM prompting. Second, downstream analyses should not rely on AUC alone or treat raw or calibrated imputed ties as observed data without error correction. Third, when researchers collect a verified subsample of missing nodes for calibration or correction, comparing PPI against a labeled-only benchmark directly tests whether imputed ties improve precision.

This study evaluates an open-weights model (Qwen3-8B) across seven masking rates and a commercial model (gpt-6-luna) at 20\% masking, under random node masking and candidate-pool sampling. The two models agree on the direction of the main findings, but only Qwen3-8B supports conclusions about masking rates, and the magnitude of calibrated LLM bias depends on how very small scores are handled (Appendix~\ref{sec:clip}). Extending this four-stage evaluation---tie recovery, connectivity scale, calibrated boundary preservation, and PPI efficiency relative to verified-only estimation---to further models, all masking rates for each model, fine-tuned architectures, and non-random node missingness will clarify when LLM-imputed nodes improve downstream social-network inference \citep{feuerriegel2026reporting}.

\section{AI Disclosure}

This study used the Qwen3-8B and GPT-6-Luna models to impute missing nodes in the network. The Claude Opus 5.5 model within Claude Code was used to refine the TeX template and generate the PDF document. Additionally, the Gemini 4 Neon model was used for grammar checking, language polishing, and the translation of selected terms.

\label{last-main-page}
\clearpage
\begingroup
\singlespacing
\small
\setlength{\bibsep}{4pt}
\bibliographystyle{plainnat}
\bibliography{refs}

@article{adamic2003friends,
  author  = {Adamic, Lada A. and Adar, Eytan},
  title   = {Friends and neighbors on the {Web}},
  journal = {Social Networks},
  volume  = {25},
  number  = {3},
  pages   = {211--230},
  year    = {2003},
  doi = {10.1016/S0378-8733(03)00009-1},
  url = {https://www.sciencedirect.com/science/article/pii/S0378873303000091}
}

@article{angelopoulos2023ppi,
  author  = {Angelopoulos, Anastasios N. and Bates, Stephen and Fannjiang, Clara and Jordan, Michael I. and Zrnic, Tijana},
  title   = {Prediction-powered inference},
  journal = {Science},
  volume  = {382},
  number  = {6671},
  pages   = {669--674},
  year    = {2023},
  doi = {10.1126/science.adi6000},
  url = {https://www.science.org/doi/10.1126/science.adi6000}
}

@article{argyle2023outofone,
  author  = {Argyle, Lisa P. and Busby, Ethan C. and Fulda, Nancy and Gubler, Joshua R. and Rytting, Christopher and Wingate, David},
  title   = {Out of one, many: Using language models to simulate human samples},
  journal = {Political Analysis},
  volume  = {31},
  number  = {3},
  pages   = {337--351},
  year    = {2023},
  doi = {10.1017/pan.2023.2},
  url = {https://doi.org/10.1017/pan.2023.2}
}

@article{banerjee2013diffusion,
  author  = {Banerjee, Abhijit and Chandrasekhar, Arun G. and Duflo, Esther and Jackson, Matthew O.},
  title   = {The diffusion of microfinance},
  journal = {Science},
  volume  = {341},
  number  = {6144},
  pages   = {1236498},
  year    = {2013},
  doi = {10.1126/science.1236498},
  url = {https://www.science.org/doi/10.1126/science.1236498}
}

@article{banerjee2019gossips,
  author  = {Banerjee, Abhijit and Chandrasekhar, Arun G. and Duflo, Esther and Jackson, Matthew O.},
  title   = {Using gossips to spread information: Theory and evidence from two randomized controlled trials},
  journal = {Review of Economic Studies},
  volume  = {86},
  number  = {6},
  pages   = {2453--2490},
  year    = {2019},
  doi = {10.1093/restud/rdz008},
  url = {https://academic.oup.com/restud/article/86/6/2453/5345571}
}

@inproceedings{chang2020convokit,
  author    = {Chang, Jonathan P. and Chiam, Caleb and Fu, Liye and Wang, Andrew and Zhang, Justine and Danescu-Niculescu-Mizil, Cristian},
  title     = {{ConvoKit}: A toolkit for the analysis of conversations},
  booktitle = {Proceedings of the 21st Annual Meeting of the Special Interest Group on Discourse and Dialogue (SIGDIAL)},
  year      = {2020},
  doi = {10.18653/v1/2020.sigdial-1.8},
  url = {https://aclanthology.org/2020.sigdial-1.8/},
  pages = {57--60},
  publisher = {Association for Computational Linguistics}
}

@inproceedings{egami2023dsl,
  author    = {Egami, Naoki and Hinck, Musashi and Stewart, Brandon M. and Wei, Hanying},
  title     = {Using imperfect surrogates for downstream inference: Design-based supervised learning for social science applications of large language models},
  booktitle = {Advances in Neural Information Processing Systems},
  volume    = {36},
  year      = {2023},
  doi = {10.52202/075280-3000},
  url = {https://doi.org/10.52202/075280-3000}
}

@article{guimera2009missing,
  author  = {Guimer{\`a}, Roger and Sales-Pardo, Marta},
  title   = {Missing and spurious interactions and the reconstruction of complex networks},
  journal = {Proceedings of the National Academy of Sciences},
  volume  = {106},
  number  = {52},
  pages   = {22073--22078},
  year    = {2009},
  doi = {10.1073/pnas.0908366106},
  url = {https://www.pnas.org/doi/10.1073/pnas.0908366106}
}

@article{handcock2010sampled,
  author  = {Handcock, Mark S. and Gile, Krista J.},
  title   = {Modeling social networks from sampled data},
  journal = {Annals of Applied Statistics},
  volume  = {4},
  number  = {1},
  pages   = {5--25},
  year    = {2010},
  doi = {10.1214/08-AOAS221},
  url = {https://doi.org/10.1214/08-AOAS221}
}

@article{huisman2009imputation,
  author  = {Huisman, Mark},
  title   = {Imputation of missing network data: Some simple procedures},
  journal = {Journal of Social Structure},
  volume  = {10},
  number  = {1},
  year    = {2009},
  doi = {10.21307/joss-2019-050},
  url = {https://reference-global.com/article/10.21307/joss-2019-050}
}

@article{jackson2012quilts,
  author  = {Jackson, Matthew O. and Rodriguez-Barraquer, Tomas and Tan, Xu},
  title   = {Social capital and social quilts: Network patterns of favor exchange},
  journal = {American Economic Review},
  volume  = {102},
  number  = {5},
  pages   = {1857--1897},
  year    = {2012},
  doi = {10.1257/aer.102.5.1857},
  url = {https://pubs.aeaweb.org/doi/abs/10.1257/aer.102.5.1857}
}

@article{kossinets2006missing,
  author  = {Kossinets, Gueorgi},
  title   = {Effects of missing data in social networks},
  journal = {Social Networks},
  volume  = {28},
  number  = {3},
  pages   = {247--268},
  year    = {2006},
  doi = {10.1016/j.socnet.2005.07.002},
  url = {https://www.sciencedirect.com/science/article/pii/S0378873305000511}
}

@article{libennowell2007link,
  author  = {Liben-Nowell, David and Kleinberg, Jon},
  title   = {The link-prediction problem for social networks},
  journal = {Journal of the American Society for Information Science and Technology},
  volume  = {58},
  number  = {7},
  pages   = {1019--1031},
  year    = {2007},
  doi = {10.1002/asi.20591},
  url = {https://onlinelibrary.wiley.com/doi/10.1002/asi.20591}
}

@article{traud2012facebook,
  author  = {Traud, Amanda L. and Mucha, Peter J. and Porter, Mason A.},
  title   = {Social structure of {Facebook} networks},
  journal = {Physica A: Statistical Mechanics and its Applications},
  volume  = {391},
  number  = {16},
  pages   = {4165--4180},
  year    = {2012},
  doi = {10.1016/j.physa.2011.12.021},
  url = {https://www.sciencedirect.com/science/article/pii/S0378437111009186}
}

@article{ziems2024css,
  author  = {Ziems, Caleb and Held, William and Shaikh, Omar and Chen, Jiaao and Zhang, Zhehao and Yang, Diyi},
  title   = {Can large language models transform computational social science?},
  journal = {Computational Linguistics},
  volume  = {50},
  number  = {1},
  pages   = {237--291},
  year    = {2024},
  doi     = {10.1162/coli_a_00502},
  url     = {https://aclanthology.org/2024.cl-1.8/}
}

@article{chang2025networks,
  author = {Chang, Serina and Chaszczewicz, Alicja and Wang, Emma and Josifovska, Maya and Pierson, Emma and Leskovec, Jure},
  title = {{LLMs} Generate Structurally Realistic Social Networks but Overestimate Political Homophily},
  journal = {Proceedings of the International AAAI Conference on Web and Social Media},
  volume = {19}, number = {1}, pages = {341--371}, year = {2025},
  doi = {10.1609/icwsm.v19i1.35820},
  url = {https://ojs.aaai.org/index.php/ICWSM/article/view/35820}
}

@article{papachristou2025networks,
  author = {Papachristou, Marios and Yuan, Yuan},
  title = {Network formation and dynamics among multi-{LLMs}},
  journal = {PNAS Nexus}, volume = {4}, number = {12}, pages = {pgaf317}, year = {2025},
  doi = {10.1093/pnasnexus/pgaf317},
  url = {https://academic.oup.com/pnasnexus/article/4/12/pgaf317/8361967}
}

@article{krause2020missing,
  author = {Krause, Robert W. and Huisman, Mark and Steglich, Christian E. G. and Snijders, Tom A. B.},
  title = {Missing data in cross-sectional networks -- An extensive comparison of missing data treatment methods},
  journal = {Social Networks}, volume = {62}, pages = {99--112}, year = {2020},
  doi = {10.1016/j.socnet.2020.02.004},
  url = {https://doi.org/10.1016/j.socnet.2020.02.004}
}

@article{wang2020postprediction,
  author = {Wang, Siruo and McCormick, Tyler H. and Leek, Jeffrey T.},
  title = {Methods for correcting inference based on outcomes predicted by machine learning},
  journal = {Proceedings of the National Academy of Sciences},
  volume = {117}, number = {48}, pages = {30266--30275}, year = {2020},
  doi = {10.1073/pnas.2001238117},
  url = {https://www.pnas.org/doi/10.1073/pnas.2001238117}
}

@article{chandrasekhar2026multiplexing,
  author = {Chandrasekhar, Arun G. and Chaudhary, Vasu and Golub, Benjamin and Jackson, Matthew O.},
  title = {Multiplexing in networks and diffusion},
  journal = {Proceedings of the National Academy of Sciences},
  volume = {123}, number = {28}, pages = {e2534923123}, year = {2026},
  doi = {10.1073/pnas.2534923123},
  url = {https://www.pnas.org/doi/10.1073/pnas.2534923123}
}

@misc{yang2025qwen3,
  author = {Yang, An and Li, Anfeng and Yang, Baosong and others},
  title = {{Qwen3} Technical Report}, year = {2025},
  eprint = {2505.09388}, archivePrefix = {arXiv}, primaryClass = {cs.CL},
  doi = {10.48550/arXiv.2505.09388},
  url = {https://arxiv.org/abs/2505.09388}
}

@article{borgatti2009network,
  author = {Borgatti, Stephen P. and Mehra, Ajay and Brass, Daniel J. and Labianca, Giuseppe},
  title = {Network Analysis in the Social Sciences},
  journal = {Science}, volume = {323}, number = {5916}, pages = {892--895}, year = {2009},
  doi = {10.1126/science.1165821}, url = {https://doi.org/10.1126/science.1165821}
}

@article{mcpherson2001birds,
  author = {McPherson, Miller and Smith-Lovin, Lynn and Cook, James M.},
  title = {Birds of a Feather: Homophily in Social Networks},
  journal = {Annual Review of Sociology}, volume = {27}, pages = {415--444}, year = {2001},
  doi = {10.1146/annurev.soc.27.1.415}, url = {https://doi.org/10.1146/annurev.soc.27.1.415}
}

@article{granovetter1973weak,
  author = {Granovetter, Mark S.},
  title = {The Strength of Weak Ties},
  journal = {American Journal of Sociology}, volume = {78}, number = {6}, pages = {1360--1380}, year = {1973},
  doi = {10.1086/225469}, url = {https://doi.org/10.1086/225469}
}

@article{robins2004missing,
  author = {Robins, Garry and Pattison, Philippa and Woolcock, Jodie},
  title = {Missing data in networks: Exponential random graph ({p*}) models for networks with non-respondents},
  journal = {Social Networks}, volume = {26}, number = {3}, pages = {257--283}, year = {2004},
  doi = {10.1016/j.socnet.2004.05.001}, url = {https://www.sciencedirect.com/science/article/pii/S0378873304000280}
}

@article{koskinen2010augmentation,
  author = {Koskinen, Johan H. and Robins, Garry L. and Pattison, Philippa E.},
  title = {Analysing exponential random graph (p-star) models with missing data using {Bayesian} data augmentation},
  journal = {Statistical Methodology}, volume = {7}, number = {3}, pages = {366--384}, year = {2010},
  doi = {10.1016/j.stamet.2009.09.007}, url = {https://doi.org/10.1016/j.stamet.2009.09.007}
}

@article{koskinen2013partially,
  author = {Koskinen, Johan H. and Robins, Garry L. and Wang, Peng and Pattison, Philippa E.},
  title = {{Bayesian} analysis for partially observed network data, missing ties, attributes and actors},
  journal = {Social Networks}, volume = {35}, number = {4}, pages = {514--527}, year = {2013},
  doi = {10.1016/j.socnet.2013.07.003}, url = {https://www.sciencedirect.com/science/article/pii/S0378873313000671}
}

@article{smith2013coverage,
  author = {Smith, Jeffrey A. and Moody, James},
  title = {Structural effects of network sampling coverage {I}: Nodes missing at random},
  journal = {Social Networks}, volume = {35}, number = {4}, pages = {652--668}, year = {2013},
  doi = {10.1016/j.socnet.2013.09.003}, url = {https://digitalcommons.unl.edu/sociologyfacpub/250/}
}

@article{kovacs2020language,
  author = {Kov{\'a}cs, Bal{\'a}zs and Kleinbaum, Adam M.},
  title = {Language-Style Similarity and Social Networks},
  journal = {Psychological Science}, volume = {31}, number = {2}, pages = {202--213}, year = {2020},
  doi = {10.1177/0956797619894557}, url = {https://www.psychologicalscience.org/journals/psychological-science/0956797619894557/}
}

@article{lu2011link,
  author = {L{\"u}, Linyuan and Zhou, Tao},
  title = {Link prediction in complex networks: A survey},
  journal = {Physica A: Statistical Mechanics and its Applications}, volume = {390}, number = {6}, pages = {1150--1170}, year = {2011},
  doi = {10.1016/j.physa.2010.11.027}, url = {https://www.sciencedirect.com/science/article/pii/S037843711000991X}
}

@article{fawcett2006roc,
  author = {Fawcett, Tom},
  title = {An introduction to {ROC} analysis},
  journal = {Pattern Recognition Letters}, volume = {27}, number = {8}, pages = {861--874}, year = {2006},
  doi = {10.1016/j.patrec.2005.10.010}, url = {https://www.sciencedirect.com/science/article/pii/S016786550500303X}
}

@inproceedings{guo2017calibration,
  author = {Guo, Chuan and Pleiss, Geoff and Sun, Yu and Weinberger, Kilian Q.},
  title = {On Calibration of Modern Neural Networks},
  booktitle = {Proceedings of the 34th International Conference on Machine Learning},
  series = {Proceedings of Machine Learning Research}, volume = {70}, pages = {1321--1330}, year = {2017},
  publisher = {PMLR}, url = {https://proceedings.mlr.press/v70/guo17a.html}
}

@incollection{platt2000probabilities,
  author = {Platt, John C.},
  title = {Probabilities for {SV} Machines},
  editor = {Smola, Alexander J. and Bartlett, Peter and Sch{\"o}lkopf, Bernhard and Schuurmans, Dale},
  booktitle = {Advances in Large-Margin Classifiers},
  publisher = {MIT Press}, pages = {61--73}, year = {2000},
  doi = {10.7551/mitpress/1113.003.0008}, url = {https://doi.org/10.7551/mitpress/1113.003.0008}
}

@article{motwani2023revisiting,
  author = {Motwani, Keshav and Witten, Daniela},
  title = {Revisiting inference after prediction},
  journal = {Journal of Machine Learning Research}, volume = {24}, number = {394}, pages = {1--18}, year = {2023},
  url = {https://jmlr.org/papers/v24/23-0896.html}
}

@article{angelopoulos2023ppiplus,
  author = {Angelopoulos, Anastasios N. and Duchi, John C. and Zrnic, Tijana},
  title = {{PPI++}: Efficient prediction-powered inference},
  journal = {The Annals of Applied Statistics},
  volume = {20},
  number = {3},
  pages = {2235--2252},
  year = {2026},
  doi = {10.1214/26-AOAS2215},
  url = {https://doi.org/10.1214/26-AOAS2215}
}

@article{horvitz1952sampling,
  author = {Horvitz, D. G. and Thompson, D. J.},
  title = {A Generalization of Sampling Without Replacement from a Finite Universe},
  journal = {Journal of the American Statistical Association}, volume = {47}, number = {260}, pages = {663--685}, year = {1952},
  doi = {10.1080/01621459.1952.10483446}, url = {https://www.tandfonline.com/doi/abs/10.1080/01621459.1952.10483446}
}

@article{rubin1976missing,
  author = {Rubin, Donald B.},
  title = {Inference and missing data},
  journal = {Biometrika}, volume = {63}, number = {3}, pages = {581--592}, year = {1976},
  doi = {10.1093/biomet/63.3.581}, url = {https://academic.oup.com/biomet/article-abstract/63/3/581/270932}
}

@inproceedings{danescu2012echoes,
  author = {Danescu-Niculescu-Mizil, Cristian and Lee, Lillian and Pang, Bo and Kleinberg, Jon},
  title = {Echoes of power: Language effects and power differences in social interaction},
  booktitle = {Proceedings of the 21st International Conference on World Wide Web},
  publisher = {ACM}, pages = {699--708}, year = {2012},
  doi = {10.1145/2187836.2187931}, url = {https://www.cs.cornell.edu/~cristian/pdfs/echoes_of_power.pdf}
}

@inproceedings{reimers2019sentence,
  author = {Reimers, Nils and Gurevych, Iryna},
  title = {Sentence-{BERT}: Sentence Embeddings using Siamese {BERT}-Networks},
  booktitle = {Proceedings of the 2019 Conference on Empirical Methods in Natural Language Processing and the 9th International Joint Conference on Natural Language Processing (EMNLP-IJCNLP)},
  publisher = {Association for Computational Linguistics}, pages = {3982--3992}, year = {2019},
  doi = {10.18653/v1/D19-1410}, url = {https://aclanthology.org/D19-1410/}
}

@inproceedings{tan2016winning,
  author = {Tan, Chenhao and Niculae, Vlad and Danescu-Niculescu-Mizil, Cristian and Lee, Lillian},
  title = {Winning Arguments: Interaction Dynamics and Persuasion Strategies in Good-faith Online Discussions},
  booktitle = {Proceedings of the 25th International Conference on World Wide Web},
  publisher = {International World Wide Web Conferences Steering Committee}, pages = {613--624}, year = {2016},
  doi = {10.1145/2872427.2883081}, url = {https://www.cs.cornell.edu/~cristian/pdfs/winning_arguments.pdf}
}

@article{newman2003mixing,
  author = {Newman, M. E. J.},
  title = {Mixing patterns in networks},
  journal = {Physical Review E}, volume = {67}, number = {2}, pages = {026126}, year = {2003},
  doi = {10.1103/PhysRevE.67.026126}, url = {https://doi.org/10.1103/PhysRevE.67.026126}
}

@article{prentice1979casecontrol,
  author = {Prentice, R. L. and Pyke, R.},
  title = {Logistic disease incidence models and case-control studies},
  journal = {Biometrika}, volume = {66}, number = {3}, pages = {403--411}, year = {1979},
  doi = {10.1093/biomet/66.3.403}, url = {https://doi.org/10.1093/biomet/66.3.403}
}

@article{bail2024generative,
  author = {Bail, Christopher A.},
  title = {Can Generative {AI} improve social science?},
  journal = {Proceedings of the National Academy of Sciences},
  volume = {121},
  number = {21},
  pages = {e2314021121},
  year = {2024},
  doi = {10.1073/pnas.2314021121},
  url = {https://www.pnas.org/doi/10.1073/pnas.2314021121}
}

@article{grossmann2023transformation,
  author = {Grossmann, Igor and Feinberg, Matthew and Parker, Dawn C. and Christakis, Nicholas A. and Tetlock, Philip E. and Cunningham, William A.},
  title = {{AI} and the transformation of social science research},
  journal = {Science},
  volume = {380},
  number = {6650},
  pages = {1108--1109},
  year = {2023},
  doi = {10.1126/science.adi1778},
  url = {https://www.science.org/doi/10.1126/science.adi1778}
}

@article{zhou2026prompt,
  author = {Zhou, Alvin and Mukerjee, Subhayan and Maslowska, Ewa and Duan, Zening and Jaidka, Kokil and Lukito, Josephine and Shugars, Sarah and Smith, Marisa A. and Trilling, Damian and Yang, Tian},
  title = {Be careful what you prompt for: Generative {AI} in computational communication research},
  journal = {Computational Communication Research},
  volume = {8},
  number = {2},
  pages = {1--34},
  year = {2026},
  doi = {10.5117/CCR2026.2.1.ZHOU},
  url = {https://doi.org/10.5117/CCR2026.2.1.ZHOU}
}

@techreport{manning2024automated,
  author = {Manning, Benjamin S. and Zhu, Kehang and Horton, John J.},
  title = {Automated Social Science: Language Models as Scientist and Subjects},
  institution = {National Bureau of Economic Research},
  type = {Working Paper},
  number = {32381},
  year = {2024},
  doi = {10.3386/w32381},
  url = {https://www.nber.org/papers/w32381}
}

@article{valenzuela2025survey,
  author = {Valenzuela, Sebasti{\'a}n and Winter, Stephan and Rivera, Sebasti{\'a}n},
  title = {Using large language models for survey research in communication: Opportunities and challenges},
  journal = {Communication and Change},
  volume = {1},
  pages = {14},
  year = {2025},
  doi = {10.1007/s44382-025-00014-z},
  url = {https://link.springer.com/article/10.1007/s44382-025-00014-z}
}

@article{ashokkumar2026experiments,
  author = {Ashokkumar, Ashwini and Hewitt, Luke and Ghezae, Isaias and Willer, Robb},
  title = {Large language models can predict the results of social science experiments},
  journal = {Nature},
  volume = {656},
  pages = {115--122},
  year = {2026},
  doi = {10.1038/s41586-026-10742-x},
  url = {https://www.nature.com/articles/s41586-026-10742-x}
}

@misc{park2026selfreports,
  author = {Park, Joon Sung and Zou, Carolyn Q. and Kamphorst, Jonne and Egan, Niles and Shaw, Aaron and Hill, Benjamin Mako and Cai, Carrie and Morris, Meredith Ringel and Liang, Percy and Willer, Robb and Bernstein, Michael S.},
  title = {{AI} Simulations Grounded in Rich Self-Reports Increase Accuracy and Reduce Distortion},
  year = {2026},
  eprint = {2411.10109v4},
  archivePrefix = {arXiv},
  primaryClass = {cs.AI},
  note = {Version 4, revised November 16, 2026; first posted in 2024},
  doi = {10.48550/arXiv.2411.10109},
  url = {https://arxiv.org/abs/2411.10109v4}
}

@article{broska2025mixed,
  author = {Broska, David and Howes, Michael and van Loon, Austin},
  title = {The Mixed Subjects Design: Treating Large Language Models as Potentially Informative Observations},
  journal = {Sociological Methods \& Research},
  volume = {54},
  number = {3},
  pages = {1074--1109},
  year = {2025},
  doi = {10.1177/00491241251326865},
  url = {https://journals.sagepub.com/doi/10.1177/00491241251326865}
}

@techreport{asirvatham2026measurement,
  author = {Asirvatham, Hemanth and Mokski, Elliott and Shleifer, Andrei},
  title = {{GPT} as a Measurement Tool},
  institution = {National Bureau of Economic Research},
  type = {Working Paper},
  number = {34834},
  year = {2026},
  month = feb,
  doi = {10.3386/w34834},
  url = {https://www.nber.org/papers/w34834}
}

@article{than2025coding,
  author = {Than, Nga and Fan, Leanne and Law, Tina and Nelson, Laura K. and McCall, Leslie},
  title = {Updating ``The Future of Coding'': Qualitative Coding with Generative Large Language Models},
  journal = {Sociological Methods \& Research},
  volume = {54},
  number = {3},
  pages = {849--888},
  year = {2025},
  doi = {10.1177/00491241251339188},
  url = {https://journals.sagepub.com/doi/10.1177/00491241251339188}
}

@article{liu2026similarity,
  author = {Liu, Siyi and Hickman, Louis and Dahlander, Linus and Piezunka, Henning},
  title = {Textual Similarity in Organizational Research: Review of Applications, Consistency of Methods, and Best Practice Recommendations},
  journal = {Organizational Research Methods},
  year = {2026},
  note = {Advance online publication},
  doi = {10.1177/10944281261432629},
  url = {https://journals.sagepub.com/doi/10.1177/10944281261432629}
}

@article{maranca2025dslimage,
  author = {Rister Portinari Maranca, Alessandra and Chung, Jihoon and Hinck, Musashi and Wolsky, Adam D. and Egami, Naoki and Stewart, Brandon M.},
  title = {Correcting the Measurement Errors of {AI}-Assisted Labeling in Image Analysis Using Design-Based Supervised Learning},
  journal = {Sociological Methods \& Research},
  volume = {54},
  number = {3},
  pages = {984--1016},
  year = {2025},
  doi = {10.1177/00491241251333372},
  url = {https://journals.sagepub.com/doi/10.1177/00491241251333372}
}

@article{kozlowski2025simulating,
  author = {Kozlowski, Austin C. and Evans, James},
  title = {Simulating Subjects: The Promise and Peril of Artificial Intelligence Stand-Ins for Social Agents and Interactions},
  journal = {Sociological Methods \& Research},
  volume = {54},
  number = {3},
  pages = {1017--1073},
  year = {2025},
  doi = {10.1177/00491241251337316},
  url = {https://journals.sagepub.com/doi/10.1177/00491241251337316}
}

@article{feuerriegel2026reporting,
  author = {Feuerriegel, Stefan and Barrie, Christopher and Crockett, M. J. and others},
  title = {A Reporting Checklist for Large Language Models in Behavioural Science},
  journal = {Nature Human Behaviour},
  volume = {10},
  number = {7},
  pages = {1182--1186},
  year = {2026},
  doi = {10.1038/s41562-026-02492-7},
  url = {https://www.nature.com/articles/s41562-026-02492-7}
}

@article{gilardi2023annotation,
  author = {Gilardi, Fabrizio and Alizadeh, Meysam and Kubli, Ma{\"e}l},
  title = {{ChatGPT} outperforms crowd workers for text-annotation tasks},
  journal = {Proceedings of the National Academy of Sciences},
  volume = {120}, number = {30}, pages = {e2305016120}, year = {2023},
  doi = {10.1073/pnas.2305016120},
  url = {https://www.pnas.org/doi/10.1073/pnas.2305016120}
}

@article{bisbee2024synthetic,
  author = {Bisbee, James and Clinton, Joshua D. and Dorff, Cassy and Kenkel, Brenton and Larson, Jennifer M.},
  title = {Synthetic Replacements for Human Survey Data? The Perils of Large Language Models},
  journal = {Political Analysis}, volume = {32}, number = {4},
  pages = {401--416}, year = {2024}, doi = {10.1017/pan.2024.5},
  url = {https://doi.org/10.1017/pan.2024.5}
}

@inproceedings{santurkar2023opinions,
  author = {Santurkar, Shibani and Durmus, Esin and Ladhak, Faisal and Lee, Cinoo and Liang, Percy and Hashimoto, Tatsunori},
  title = {Whose Opinions Do Language Models Reflect?},
  booktitle = {Proceedings of the 40th International Conference on Machine Learning},
  series = {Proceedings of Machine Learning Research}, volume = {202},
  pages = {29971--30004}, year = {2023}, publisher = {PMLR},
  url = {https://proceedings.mlr.press/v202/santurkar23a.html}
}

@inproceedings{aher2023simulation,
  author = {Aher, Gati V. and Arriaga, Rosa I. and Kalai, Adam Tauman},
  title = {Using Large Language Models to Simulate Multiple Humans and Replicate Human Subject Studies},
  booktitle = {Proceedings of the 40th International Conference on Machine Learning},
  series = {Proceedings of Machine Learning Research}, volume = {202},
  pages = {337--371}, year = {2023}, publisher = {PMLR},
  url = {https://proceedings.mlr.press/v202/aher23a.html}
}
\endgroup

\clearpage

\appendix
\section{Additional results and reporting details}

\subsection{Calibrated homophily estimates by feature set}

Table~\ref{tab:a1} reports feature-set comparisons at 20\% and 80\% masking. The village results show attenuation across all Qwen3-8B information conditions, including when caste attributes are explicitly provided, though it is smaller with attributes than with structure alone in Karnataka. The Facebook100 attribute-only Qwen3-8B configuration shows positive bias, its D+S configuration is close to the benchmark, and its structure-only configuration shows attenuation. Input information changes both the magnitude and direction of calibrated homophily bias.

\begin{table}[h]
\centering\small
\caption{Relative bias (\%) of the same-group coefficient after calibration, averaged over ten verified-set draws. The group attribute is caste in the village datasets and dorm membership in Facebook100. Values are rounded to whole percentages. LLM columns are Qwen3-8B.}
\label{tab:a1}
\begin{tabular}{lrrrrrrr}
\toprule
Dataset & Masked & Logit D & Logit S & Logit D+S & LLM D & LLM S & LLM D+S \\
\midrule
Karnataka W1 & 20\% & $+16$ & $-26$ & $+5$ & $-27$ & $-38$ & $-23$ \\
Karnataka W1 & 80\% & $+40$ & $-87$ & $+10$ & $-64$ & $-92$ & $-78$ \\
Karnataka W2 & 20\% & $+15$ & $-23$ & 0 & $-16$ & $-24$ & $-19$ \\
Karnataka W2 & 80\% & $+36$ & $-72$ & $+7$ & $-30$ & $-73$ & $-67$ \\
RCT villages & 20\% & $-2$ & $-40$ & $-1$ & $-40$ & $-40$ & $-27$ \\
RCT villages & 80\% & $-39$ & $-96$ & $-40$ & $-96$ & $-96$ & $-74$ \\
Facebook100 & 20\% & $+1$ & $-23$ & $+2$ & $+4$ & $-23$ & $-2$ \\
Facebook100 & 80\% & $+3$ & $-91$ & 0 & $+22$ & $-91$ & $+1$ \\
\bottomrule
\end{tabular}
\end{table}

\begin{table}[h]
\centering\small
\caption{Two LLMs at 20\% masking: relative bias (\%) of the calibrated same-group coefficient. The first block applies the alternative $10^{-6}$ floor; the second is the main analysis.}
\label{tab:a2}
\begin{tabular}{lrrrrrrrrr}
\toprule
 & \multicolumn{3}{c}{Qwen3-8B, floor $10^{-6}$} & \multicolumn{3}{c}{Qwen3-8B, main} & \multicolumn{3}{c}{gpt-6-luna} \\
Dataset & D & S & D+S & D & S & D+S & D & S & D+S \\
\midrule
Karnataka W1 & $-43$ & $-44$ & $-39$ & $-27$ & $-38$ & $-23$ & $-33$ & $-31$ & $-26$ \\
Karnataka W2 & $-44$ & $-42$ & $-40$ & $-16$ & $-24$ & $-19$ & $-39$ & $-35$ & $-26$ \\
RCT villages & $-40$ & $-40$ & $-40$ & $-40$ & $-40$ & $-27$ & $-39$ & $-40$ & $-31$ \\
Facebook100 & $+4$ & $-23$ & $-12$ & $+4$ & $-23$ & $-2$ & $+14$ & $-23$ & $-6$ \\
\bottomrule
\end{tabular}
\end{table}

\subsection{Sensitivity to the score floor}
\label{sec:clip}

Calibration applies a logit transformation, so very small scores need a floor. Between 47\% and 100\% of Qwen3-8B scores at 20\% masking, depending on the dataset and feature set, lie below $10^{-6}$; flooring them there assigns one value and discards their ranking. Across all rates, that floor changes the median bias of the same-group coefficient for attribute-informed Qwen3-8B from $-29.6\%$ to $-60.2\%$, the LLM coefficient in Table~\ref{tab:reg} from $-0.144$ to $-0.284$, and the within-group share bias from $-7.6$ to $-12.0$ points. The gpt-6-luna D+S median at 20\% masking is $-26\%$, $-26\%$, and $-27\%$ with floors of $10^{-6}$, $4.8\times10^{-7}$, and $10^{-8}$. Scores from the conventional models in the village and Facebook data do not fall below $10^{-6}$ in the 80\% masking cells I checked.

\subsection{Evaluation settings}

The experiment uses seed 0. Ten repeated draws vary the verified egos while retaining the masks and candidate pools. The verification budget is approximately 10\% of masked nodes, with a small-sample adjustment. Dyadic confidence intervals use a linearized ego bootstrap. Qwen3-8B uses FP8 weights and is served through vLLM. gpt-6-luna was accessed through the OpenAI API (Batch, with a small number of direct calls) with reasoning disabled. The API returns log-probabilities for few tokens, so a missing Yes or No probability is recovered as the remaining mass; values are quantized at about $10^{-6}$, and 2--99\% of scores are exactly zero depending on the dataset and feature set. Ties among these scores reduce the resolution of its AUC and calibration.

\end{document}